\pdfoutput=1
\documentclass[11pt,letterpaper]{article}
\usepackage[margin=1in]{geometry}
\usepackage{amsmath,amssymb,amsthm}
\usepackage{enumitem,xcolor,tikz}
\usepackage[margin=18pt,font=small,labelfont=bf]{caption}
\usepackage[hypertexnames=false,colorlinks=true,linkcolor=teal!60!black,citecolor=teal!60!black,urlcolor=teal!60!black]{hyperref}
\hypersetup{pdftitle={Optimal Distance and Near-Optimal Routing Labels for Planar Graphs},pdfauthor={Noy Rotbart, David Adjiashvili}}

\newtheorem{theorem}{Theorem}
\newtheorem{lemma}[theorem]{Lemma}

\newcommand{\pref}{\operatorname{pref}}
\newcommand{\scount}{\operatorname{sc}}
\newcommand{\Ot}{\widetilde{O}}
\newcommand{\s}[1]{\texttt{#1}}

\setlist{topsep=2pt,itemsep=2pt,parsep=0pt}
\title{Optimal Distance and Near-Optimal Routing Labels\\ for Planar Graphs}
\author{Noy Rotbart\\ \small Churney, Copenhagen\\ \small \texttt{noy@churney.io} \and David Adjiashvili\\ \small Drone Harmony\\ \small \texttt{david@droneharmony.com}}
\date{4 January 2027}

\begin{document}
\maketitle

\begin{abstract}
We show that the vertices of every unweighted planar graph on $n$ vertices have exact distance labels of $O(n^{1/3})$ bits. This matches the lower bound of Gavoille, Peleg, P\'erennes and Raz. We also give exact routing labels of $\Ot(n^{1/3})$ bits, which is optimal up to logarithmic factors. The paper has two parts. The first is a short proof of $\Ot(n^{1/3})$ bits for both problems. The second removes the logarithms for distances.
\end{abstract}

\section{Introduction}

A \emph{distance labeling scheme} gives each vertex of a graph a bit string, its \emph{label}, so that a fixed decoder computes the distance $d(u,v)$ from the labels of $u$ and $v$ alone~\cite{Pel00,GPPR04}. In a \emph{routing labeling scheme} the decoder returns the first edge of a shortest path from $u$ to $v$. For unweighted planar graphs on $n$ vertices, Gavoille, Peleg, P\'erennes and Raz~\cite{GPPR04} proved that distance labels need $\Omega(n^{1/3})$ bits, gave labels of $O(\sqrt n\log n)$ bits, and asked for the right answer. The upper bound was improved to $O(\sqrt n)$ in~\cite{GU23}. For vertices on one face, $\Ot(n^{1/3})$ bits suffice~\cite{RW26}. Here $\Ot$ hides factors $\log^{O(1)}n$.

\begin{theorem}\label{thm:opt}
The vertices of every unweighted undirected planar graph on $n$ vertices have labels of $O(n^{1/3})$ bits from which a fixed decoder computes the distance of any two vertices.
\end{theorem}

\begin{theorem}\label{thm:main}
They also have labels of $\Ot(n^{1/3})$ bits from which a fixed decoder computes, for any two vertices $u\ne v$ of one component, the distance $d(u,v)$ and a neighbor $z$ of $u$ with $d(z,v)=d(u,v)-1$. These labels can be computed deterministically in polynomial time.
\end{theorem}

The bound for routing is optimal up to logarithmic factors, since some labels need $\Omega(n^{1/3})$ bits~\cite{AGM05}. Shortest-path separators alone give $O(\sqrt n\log n)$ bits. Sections~\ref{sec:path} to~\ref{sec:signs} prove Theorem~\ref{thm:main}, and can be read on their own. Sections~\ref{sec:vec} to~\ref{sec:many} prove Theorem~\ref{thm:opt}.

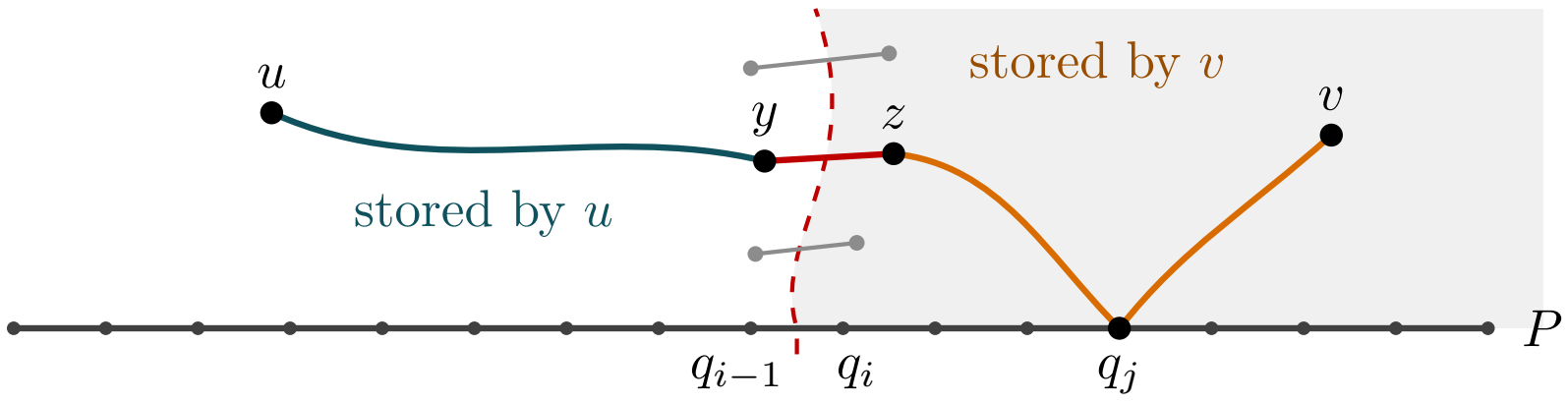
\begin{figure}[ht]
\centering
\begin{tikzpicture}[x=0.62cm,y=0.5cm,every node/.style={font=\small}]
\definecolor{bar}{RGB}{15,82,94}
\fill[black!6] (0.5,0) .. controls (0.2,1.2) and (1.3,2.2) .. (0.7,4.3) -- (8.6,4.3) -- (8.6,0) -- cycle;
\draw[black!75,very thick] (-8,0)--(8,0);
\foreach \x in {-8,-7,...,8} \fill[black!75] (\x,0) circle (1.3pt);
\draw[red!75!black,dashed,thick] (0.5,-0.35) -- (0.5,0) .. controls (0.2,1.2) and (1.3,2.2) .. (0.7,4.3);
\node[below] at (-0.15,-0.1) {$q_{i-1}$};
\node[below] at (1.15,-0.1) {$q_i$};
\node[right] at (8.15,0) {$P$};
\foreach \a/\b/\c/\d in {0.05/1.0/1.15/1.15,0.0/3.5/1.5/3.7}{
  \draw[black!45,thick] (\a,\b)--(\c,\d); \fill[black!45] (\a,\b) circle (1.5pt) (\c,\d) circle (1.5pt);}
\coordinate (u) at (-5.2,2.9); \coordinate (y) at (0.15,2.25); \coordinate (z) at (1.55,2.35);
\coordinate (q) at (4,0); \coordinate (v) at (6.3,2.6);
\draw[bar,very thick] (u) .. controls (-3.4,1.9) and (-1.7,2.8) .. (y);
\draw[red!75!black,very thick] (y)--(z);
\draw[orange!85!black,very thick] (z) .. controls (2.7,2.2) and (3.2,1.0) .. (q) .. controls (4.7,1.1) and (5.4,1.6) .. (v);
\foreach \p/\n/\w in {u/u/above,v/v/above,y/y/above,z/z/above} {\fill (\p) circle (2.2pt); \node[\w=1pt] at (\p) {$\n$};}
\fill (q) circle (2.2pt); \node[below] at (4,-0.1) {$q_j$};
\node[bar] at (-2.9,1.55) {stored by $u$};
\node[orange!60!black,anchor=west] at (2.15,3.55) {stored by $v$};
\end{tikzpicture}
\caption{The cut of the edge $q_{i-1}q_i$. The vertices on the gray side are closer to $q_i$. A path from $u$ to the right half of $P$ crosses the cut on some edge $yz$. For each such edge, $u$ stores its distance to $y$, and $v$ stores the least length of a walk from $z$ over the right half of $P$ to $v$.}
\label{fig:cut}
\end{figure}

\paragraph{The idea.}
Let $P=(q_0,\dots,q_k)$ be a shortest path that separates $u$ from $v$. Then $d(u,v)=\min_j\{d(u,q_j)+d(v,q_j)\}$, and we want to compute this minimum from two short labels. Cut the plane open along $P$. For each edge $q_{i-1}q_i$ of $P$, some vertices are closer to $q_{i-1}$ and the others closer to $q_i$. The edges between the two groups form a cut. All these cuts together have only $O(n)$ edges, so some cut near the middle of $P$ has $O(n/k)$ edges. If $u$ is on the left of it, then every path from $u$ to the right half of $P$ crosses one of these edges (Figure~\ref{fig:cut}). So $O(n/k)$ numbers in each label give the minimum over the right half, and we continue with the left half.

This is cheap while the part of $P$ is longer than $n^{2/3}$. For a part of length $\ell\le n^{2/3}$ we use that the distance to $q_j$ changes by $\pm1$ from $j$ to $j+1$ (after subdividing all edges). So each vertex has a vector of $\ell$ signs, and by planarity two such vectors cannot interleave much. Section~\ref{sec:signs} shows that labels of $\Ot(\sqrt\ell)=\Ot(n^{1/3})$ bits then give the minimum.

\paragraph{Without logarithms.}
Only parts of $P$ with length close to $n^{2/3}$ cost too much. For them we do not store the distances to a cut of $d\approx n^{1/3}$ edges, but only their differences along the cut. These are $d$ integers with sum $O(d^2)$, so $O(1)$ bits for each of them are enough to know all sums up to an error of $O(d)$. The exact minimum is then found by a search in a binary tree, in which two labels have to agree only on remainders (Section~\ref{sec:tree}). This gives $O(n^{1/3})$ bits for one length. To sum over all lengths, we need a little less if the cut has more edges. This is the longest part of the proof (Section~\ref{sec:many}).

\paragraph{Related work.}
Alstrup and Jensen~\cite{AJ26} independently proved a bound of $O(n^{1/3}\log^{12}n)$ bits for distances on 24 December 2026. They also announced $O(n^{1/3})$ bits, with the proof to follow in a revision. As of 4 January 2027, no such proof has appeared. Their proof of the first bound also sorts a pivot and uses a similar potential. They do not consider routing. A manuscript of the first author with both bounds of Theorem~\ref{thm:main} was shared with colleagues before 24 December 2026. Building on the first version of this paper, Shalunov~\cite{Sha27} gave a proof with $O(n^{1/3})$ bits for distances. Sections~\ref{sec:vec} to~\ref{sec:many} follow his note. The passage to differences along a cut, the ranks with masses and scales, the tree with remainders, the projection and the use of further masses are his, and so are the varying weights in Section~\ref{sec:count}. We simplify the proof. One fixed-point argument (Lemma~\ref{lem:kkm}) replaces his separate choices of masses, and the count in Section~\ref{sec:last} is shorter. His construction takes polynomial time, and ours for Theorem~\ref{thm:opt} does not. We also use shortest-path separators~\cite{LT79,Tho04}, the restriction on pairs of distance vectors that Li and Parter~\cite{LP19} used for counting them, and cuts as in~\cite{RW26}.

\section{Meeting on a shortest path}\label{sec:path}

For a vector $x$ write $\pref_x(i)=x_1+\dots+x_i$, with $\pref_x(0)=0$. For two vectors $x,x'$ let $\scount(x,x')$ be the number of sign changes in $x-x'$ after zeros are deleted. We consider families of vectors with
\begin{equation}\tag{$\star$}\label{eq:star}
 \scount(x,x')\le 2\qquad\text{for all $x,x'$ in the family.}
\end{equation}

\begin{theorem}\label{thm:signs}
Let $X,Y\subseteq\{-1,+1\}^k$ be families with~\eqref{eq:star}. The members of $X$ and $Y$ have labels of $\Ot(\sqrt k)$ bits from which a fixed decoder computes, for all $x\in X$ and $y\in Y$,
\[ M(x,y)=\min_{0\le i\le k}\bigl(\pref_x(i)+\pref_y(i)\bigr). \]
\end{theorem}

We prove this in Section~\ref{sec:signs}. In this section we derive the following lemma. Let $H$ be a connected bipartite planar graph on $m$ vertices, $P=(q_0,\dots,q_k)$ a shortest path in $H$, and let $0\le w_j<L$ be integers, for $0\le j\le k$, where $L\le\log^{O(1)}m$.

\begin{lemma}\label{lem:path}
The vertices of $H$ have labels of $\Ot(m^{1/3})$ bits that give, for any two vertices $u,v$,
\[ \min_j\bigl\{L\bigl(d_H(u,q_j)+d_H(v,q_j)\bigr)+w_j\bigr\}. \]
\end{lemma}
For distances we need only $L=1$ and $w=0$. For routing we use $w$ to find a minimizing $j$.

\paragraph{Cutting along $P$.}
If $k=0$, store the distance to $q_0$. Otherwise cut the sphere open along $P$. This gives a graph $S$ drawn in a disk, whose boundary consists of two copies $P^0,P^1$ of $P$ with common ends. We write $q_j^0,q_j^1$ for the copies of $q_j$. Walks in $S$ are also walks in $H$, so $S$ is bipartite and $P^0,P^1$ are shortest paths in $S$. Conversely, a shortest path from $u$ to $q_j$ can follow $P$ once it meets $P$, so it is also a path in $S$, from a copy of $u$ to $q_j^0$ or $q_j^1$. Hence it suffices to find, for all copies $u',v'$ of $u,v$ and all $\sigma,\tau\in\{0,1\}$, the minimum of $L(f(j)+g(j))+w_j$, where
\[ f(j)=d_S(u',q_j^\sigma)\quad\text{and}\quad g(j)=d_S(v',q_j^\tau). \]
We fix $\sigma,\tau$, and write $u,v$ for $u',v'$.

\paragraph{Two vertices.}
For vertices $a,b$ of $S$ let $h(z)=d_S(a,z)-d_S(b,z)$. If $h(z)<c$, then the same holds on a shortest path from $z$ to $a$. If $h(z)\ge c$, then the same holds on a shortest path from $z$ to $b$. So the set $\{h<c\}$ and its complement are both connected, and they cannot alternate on the boundary of the disk: there are no boundary vertices $z_1,z_2,z_3,z_4$ in this cyclic order with $z_1,z_3$ in one set and $z_2,z_4$ in the other.

Consequently the steps $h(q_j^\sigma)-h(q_{j-1}^\sigma)$, $1\le j\le k$, change their sign at most twice. Otherwise, up to exchanging $a$ and $b$, there are $j_0<\dots<j_4$ such that $h$ goes up, down, up and down between them. If $h$ is smaller at $j_0$ than at $j_3$, then $j_0,j_1,j_2,j_3$ alternate for a suitable $c$, and otherwise $j_1,j_2,j_3,j_4$ do. So the families of step vectors of $f$ and of $g$ satisfy~\eqref{eq:star}.

\paragraph{Cuts.}
No vertex has the same distance to $q_{i-1}^\sigma$ and $q_i^\sigma$, as $S$ is bipartite. Let $E_i^\sigma$ be the set of edges $ab$ of $S$ such that $a$ is closer to $q_{i-1}^\sigma$ and $b$ is closer to $q_i^\sigma$, or the other way round. For an edge $ab$ the function $h$ has only the values $\pm1$, and $ab\in E_i^\sigma$ if and only if these values differ at $q_{i-1}^\sigma$ and $q_i^\sigma$. As the sets $\{h=1\}$ and $\{h=-1\}$ do not alternate, this happens for at most two $i$ for each $\sigma$. Since $S$ has $O(m)$ edges, we get
\begin{equation}\label{eq:cuts}
 \sum_{i=1}^k\bigl(|E_i^0|+|E_i^1|\bigr)=O(m).
\end{equation}

\paragraph{Long intervals.}
Each pair of a vertex $u$ and a side $\sigma$ has a current interval of indices, at first $[0,k]$. Consider an interval $[s,t]$ of length $\ell=t-s>m^{2/3}$. By~\eqref{eq:cuts} there is an index $i$ in its middle half with $|E_i^0|+|E_i^1|=O(m/\ell)$. We split the interval into $[s,i-1]$ and $[i,t]$. If $u$ is closer to $q_{i-1}^\sigma$, we say that it is on the left, and the left part becomes its new interval. Otherwise it is on the right, and takes the right part.

Let $u$ be on the left, and let $v$ with its side $\tau$ have the same interval $[s,t]$. All $q_j^\sigma$ with $j\ge i$ are on the right, as $P^\sigma$ is a shortest path. So every path from $u$ to them contains an edge $yz\in E_i^\sigma$ with $y$ on the left and $z$ on the right, and
\begin{equation}\label{eq:cross}
 \min_{i\le j\le t}\{L(f(j)+g(j))+w_j\}=\min_{yz\in E_i^\sigma}\bigl\{L(d_S(u,y)+1)+\min_{i\le j\le t}\{L(d_S(z,q_j^\sigma)+g(j))+w_j\}\bigr\}.
\end{equation}
The label of $u$ contains the numbers $d_S(u,y)$, and that of $v$ the inner minima. If $v$ is also on the left, then we know the minimum over the right part, and both continue with the left part. If $v$ is on the right, then we get the minimum over the left part in the same way, with $u$ and $v$ exchanged, and we are done. The other cases are symmetric. Each vertex stores these $O(m/\ell)$ numbers for both roles, both parts and all sides. The length of its interval falls by a constant factor in each step, so these are $O(m/m^{2/3})=O(m^{1/3})$ numbers in total.

\paragraph{Short intervals.}
If $u$ and $v$ reach the same interval $[s,t]$ of length $\ell\le m^{2/3}$, then it remains to find the minimum over $[s,t]$. The vertices store $f(s)$, $g(s)$ and $w_s$. For every step from $j-1$ to $j$ take a block of $4L$ signs, in which the signs $+1$ come first, and with sum
\[ 2L\,(f(j)-f(j-1))\ \text{ for }u,\qquad 2L\,(g(j)-g(j-1))+2(w_j-w_{j-1})\ \text{ for }v. \]
This is possible, since the sums are even and smaller than $4L$ in absolute value. In a block the sum of the two vectors first increases, then stays constant and then decreases, so the minimum of the prefix sums is attained at the end of a block. So half of this minimum, plus $L(f(s)+g(s))+w_s$, is the number we want. Two vectors for $u$'s, or two vectors for $v$'s, differ in each block by entries of only one sign, which is the sign of the difference of their steps, since the numbers $w_j$ cancel. So~\eqref{eq:star} still holds, and Theorem~\ref{thm:signs} gives labels of $\Ot(\sqrt{L\ell})=\Ot(m^{1/3})$ bits. This proves Lemma~\ref{lem:path}.\hfill$\square$

\section{Distances}\label{sec:dist}

We may assume that the graph is simple and connected, as labels can contain the name of the component. Subdivide every edge once~\cite{MWW22}. This gives a bipartite graph with $O(n)$ vertices, in which all distances are doubled.

Now we recursively take the graph apart into connected \emph{pieces}. Given a piece with $m$ vertices, take a breadth-first tree. By Lipton and Tarjan~\cite[Lemma~2]{LT79}, there are two paths in the tree that start in the root, such that without their vertices all components have at most $2m/3$ vertices. Both are shortest paths in the piece. Remove them, and continue with the components. We stop at pieces of at most three vertices and store all their distances.

For both paths of each piece store the labels of Lemma~\ref{lem:path} with $L=1$ and $w=0$. The decoder returns the smallest number that it gets from the common pieces of $u$ and $v$, divided by two. Each such number is the length of a walk from $u$ to $v$. On the other hand, consider a shortest path from $u$ to $v$, and the last piece that contains all of it. If this piece is not one of the last ones, then the path meets one of the two removed paths, and the number that we get there is $d(u,v)$. The sizes of the pieces that contain a vertex decrease geometrically. So the labels have $\Ot(n^{1/3})$ bits. This proves the part of Theorem~\ref{thm:main} on distances.

\section{Routing}\label{sec:route}

Consider a piece $H$ with $m$ vertices and one of its two paths, $P$, such that $d_H(u,v)=\min_j\{d_H(u,q_j)+d_H(v,q_j)\}$. If $u\notin P$, then the first edge of a shortest path from $u$ to any minimizing $q_j$ is correct. So we have to find a minimizing index $j$, and then the first edge. The case $u\in P$ comes last. Each edge found in this way leads from $u$ to the middle of an edge $uz$ of the original graph, and we store it with the name of $z$.

\paragraph{Finding an index.}
As before we consider the disk $S$, with copies $u',v'$ and sides $\sigma,\tau$ for which the minimum is attained. Let $A$ be the set of indices $j$ that attain it. There are only $O(m^2)$ different sets $A$.

Give each index $j$ an independent random priority $r_j\in\{0,\dots,R\}$ with $\Pr(r_j\ge t)=2^{-t}$ for $0\le t\le R=\lceil\log_2(k+1)\rceil$. Then the highest priority in $A$ occurs only once with constant probability. Indeed, for $|A|=a\ge2$ and $t=\lceil\log_2a\rceil$, exactly one index in $A$ has priority at least $t$ with probability $a2^{-t}(1-2^{-t})^{a-1}\ge1/(2e)$. So there are $O(\log m)$ assignments of priorities such that for each $A$ one of them is good. The method of conditional probabilities finds them in polynomial time.

For each of these assignments, each binary digit of $j$ and each $c\in\{0,1\}$, use Lemma~\ref{lem:path} with
\[ L=2(R+1),\qquad w_j=2(R-r_j)+[\text{the digit of }j\text{ is not }c]. \]
The result modulo $L$ is the least $w_j$ with $j\in A$. It is even if and only if an index in $A$ of highest priority has the digit $c$. If this holds for both $c$ for some digit, then there are two such indices, and we go to the next assignment. Otherwise the digits give the only index in $A$ of highest priority. These are $O(\log^2m)$ labels of $\Ot(m^{1/3})$ bits.

\paragraph{Finding the first edge.}
Let $u\notin P$. Take a shortest-path tree of $S$ with root $u$. For each edge at $u$ consider the vertices of $P^\sigma$ below it in the tree. Below the edge and elsewhere the tree is connected, so these two sets cannot alternate on the boundary of the disk. Therefore, if the tree reaches $P^\sigma$ over $D$ different edges at $u$, then at most $D+1$ intervals of indices tell which edge leads to $q_j^\sigma$~\cite{SK85}. If $D<m^{1/3}$, then $u$ stores these intervals and edges. For all other $u$, every $v$ stores the first edge from $u$ to $v$ in $H$. By the next lemma for $S$ and $P^\sigma$, there are only $O(m^{1/3})$ such $u$.

\begin{lemma}\label{lem:fans}
Let $P$ be a shortest path in a planar graph on $N$ vertices, and take a shortest-path tree for every root. For at most $O(N/D^2)$ roots outside $P$, the tree reaches $P$ over at least $D$ different edges at the root.
\end{lemma}
\begin{proof}
We may assume that $D$ is large. Let $U$ be the set of these roots. For each $u\in U$ and $D$ of the edges at $u$, take a path in the tree from $u$ over this edge to its first vertex on $P$. These $D$ paths are disjoint apart from $u$. Those with length below $D/10$ end in a part of $P$ of length at most $D/5$, so there are fewer than $D/4$ of them. We keep the others, at least $\frac34D$ \emph{long} paths for each $u$. In particular $D^2=O(N)$ if $U\neq\emptyset$.

Let $\eta>0$ be a small constant and $r=\lfloor\eta^2D^2\rfloor$. An $r$-division~\cite{KMS13} gives a set $B$ of $O(N/\sqrt r)$ vertices, such that each component $C$ of the graph without $B$ has at most $r$ vertices and $d_C=O(\sqrt r)=O(\eta D)$ neighbors in $B$. If $u\in U$ is in a component $C$, then at most $d_C$ of its long paths reach $B$, and at most $10r/D$ stay in $C$. For small $\eta$ these are fewer than $\frac34D$, a contradiction. So $U\subseteq B$.

Now follow each long path from $u\in U$ until it returns to $B$, if it does so. It goes directly to another vertex of $B$, or it first enters a component $C$. We count the paths of all $u\in U$ together.
\begin{itemize}
\item \emph{Direct edges, and returns through components with $d_C\le2$.} Different paths of $u$ return to different vertices. Replace each such component with $d_C=2$ by an edge. We get a planar graph on $B$, and each of its edges is used at most once in each direction. So there are $O(|B|)$ such paths.
\item \emph{Components with $d_C\ge3$ and at most two neighbors in $U$.} At most $2d_C$ paths return through $C$. For any $A\subseteq B$, contract the components with at least three neighbors in $A$. If there are $t$ of them, with $e$ edges to $A$, then $3t\le e\le2(t+|A|)$ by planarity, so $e\le6|A|$. For $A=B$ we get $\sum d_C=O(|B|)$.
\item \emph{Components with at least three neighbors in $U$.} They have at most $6|U|$ edges to $U$ after the contraction, by the same bound for $A=U$. For each of these edges at most $d_C$ paths return, and at most $10r/D$ do not. Together these are $O(\eta D|U|)$ paths.
\item \emph{Paths that do not return, in components with at most two neighbors in $U$.} The paths of one $u$ are disjoint, so all these paths have at most $2N$ vertices outside $B$. As they are long, there are $O(N/D)$ of them.
\end{itemize}
Altogether $\frac34D|U|\le O(|B|+N/D)+O(\eta D|U|)$. Choose $\eta$ so small that the last term is at most $\frac14D|U|$. Since $|B|=O(N/D)$ for this $\eta$, we get $|U|=O(N/D^2)$.
\end{proof}

\paragraph{Sources on the path.}
It remains to route from the vertices $u\in P$. The distance from $u$ to $v$ in $H$ is the least distance of their copies in $S$, as a shortest path can follow $P$ until it leaves $P$ for the last time. So it suffices to route in $S$ from all vertices on the boundary of the disk. We call them the \emph{sources}.

We take $S$ apart as in Section~\ref{sec:dist}, with one change. In each piece the remaining sources are still on one face. Add a new vertex in this face, join it to all sources, and use it as the root of the breadth-first tree. The root gets weight zero in the separator lemma. All sources are at distance one from the root. So, without the root, each of the two paths from the lemma is a shortest path in the piece and contains exactly one source, its first vertex. For these at most two sources, each vertex $v$ of the piece stores its distance and the first edge from the source to $v$. For all other sources $u$ in the piece, $u$ is not on the two paths, and we can route from $u$ as above. Then we remove the two paths and continue with the components that contain sources. For pieces of at most three vertices we store everything.

As in Section~\ref{sec:dist}, the smallest distance over all common pieces is correct, and where it is attained we find the first edge. The sizes decrease geometrically, so we need $\Ot(m^{1/3})$ bits for $P$, and $\Ot(n^{1/3})$ bits in total. This proves Theorem~\ref{thm:main}.\hfill$\square$

\section{The minimum of two sign vectors}\label{sec:signs}

In this section we prove Theorem~\ref{thm:signs}, and so finish the proof of Theorem~\ref{thm:main}. We write \s{+} and \s{-} for the entries. For example, $x=\s{--+++}$ and $y=\s{---++}$ have the sums $0,-2,-4,-4,-2,0$, so $M(x,y)=-4$.

\paragraph{Why a square root?}
Write $y\le p$ if $y_i\le p_i$ for all $i$. Suppose that the family $Y$ is a chain in this order. We will see that for any $p\in Y$ the coordinates can be split into two parts, such that only one part matters for the $y<p$, and only the other for the $y>p$. Each $x\in X$ still needs both. Then exchange the roles of $X$ and $Y$. If both splits are even, then after two steps each vector is in two subproblems of a quarter of the length. This gives $T(k)=2T(k/4)+O(1)=O(\sqrt k)$ numbers for each vector.

\subsection{Sorting a pivot}

Let $p$ be a sign vector, the \emph{pivot}. We call $y$ \emph{comparable} with $p$ if $y\le p$ or $y\ge p$. Suppose first that in $p$ all minuses come before all pluses. If $y\le p$, then $y$ starts with minuses at all minuses of $p$. There the sum with any $x$ does not increase, so we can start to look for the minimum after these coordinates. If $y\ge p$, then $y$ ends with pluses at all pluses of $p$, and we can stop before them.

For general $p$, move the minuses to the front, by exchanging neighbors $(\s{+},\s{-})$ in $p$ until none are left. Whenever we do this at positions $(i,i+1)$,
\begin{itemize}
\item exchange the entries $i$ and $i+1$ in all $y\in Y$ that are comparable with $p$,
\item in each $x\in X$ with $(\s{-},\s{+})$ at these positions, replace this by $(\s{+},\s{-})$.
\end{itemize}
This does not change $M(x,y)$. Indeed, only the prefix sum at $i$ changes. It matters only if it is smaller than those at $i-1$ and $i+1$, that is, if $x$ and $y$ both have $(\s{-},\s{+})$ at $(i,i+1)$. Before the exchange $y$ does not have this, as $p$ has $(\s{+},\s{-})$ and $y$ is comparable with $p$. Afterwards $x$ does not have it.

\begin{lemma}\label{lem:sort}
Let $I$ and $J$ be the sets of positions of the minuses and pluses of $p$. After sorting, each $x\in X$ has become $x^-x^+$ with $|x^-|=|I|$ and $|x^+|=|J|$, and each comparable $y$ has become $y_Iy_J$, where $y_I$ and $y_J$ are its restrictions to $I$ and $J$. With $c(x)=\pref_{x^-}(|I|)-|I|$ we have
\begin{equation}\label{eq:pivot}
M(x,y)=\begin{cases}c(x)+M(x^+,y_J)&\text{if }y<p,\\ c(x)&\text{if }y=p,\\ M(x^-,y_I)&\text{if }y>p.\end{cases}
\end{equation}
Moreover, $\scount(x^-,x'^-)+\scount(x^+,x'^+)\le\scount(x,x')$ for all $x,x'\in X$.
\end{lemma}
\begin{proof}
We exchange only different signs of $p$, so $I$ and $J$ keep their order. Now~\eqref{eq:pivot} is the case of a sorted pivot above. For the last statement consider one step and the entries of $x$ and $x'$ at $(i,i+1)$. If these two pairs are comparable, then the nonzero entries of their difference have only one sign, and sorting both pairs keeps this sign and the number of these entries. Otherwise the pairs are $(\s{+},\s{-})$ and $(\s{-},\s{+})$. Then they become equal, and two nonzero entries of $x-x'$ disappear. So the signs that remain at the end are a subsequence of the original ones.
\end{proof}

\subsection{The recursion}\label{sec:rec}

We also need a way to proceed if many vectors are not comparable with the pivot. Then we cut all vectors after $t$ coordinates. With $x=x'x''$ and $y=y'y''$ we have
\begin{equation}\label{eq:cut}
M(x,y)=\min\{M(x',y'),\ \pref_x(t)+\pref_y(t)+M(x'',y'')\}.
\end{equation}
Here both $x$ and $y$ need both halves. But two vectors that are not comparable have a sign change, and a cut does not increase the number of sign changes.

We allow several copies of a vector, and all sizes $|X|,|Y|$ count copies. Let $S(X)=\sum_{x,x'\in X}\scount(x,x')$. Let $N$ be the number of copies at the beginning, and put
\[ L=64\lceil\log_2(4(k+N))\rceil,\qquad K=12L^{13}. \]
Each subproblem has two weights $c_X,c_Y>0$ with $c_Xc_Y=1$. At first both are one. Consider a subproblem with vectors of length $\ell$. We name the families such that $c_Y\le1$, and apply the first rule that fits.

\begin{enumerate}
\item \emph{Table.} Let one family be at least $\ell^3$ times as large as the other. Each copy in the smaller family stores the values $M$ for all different vectors of the larger one. Each copy in the larger family stores the number of its vector.
\item \emph{Cut.} If $K S(Y)\ge L|Y|^2$, cut all vectors in the middle, at $t=\lfloor\ell/2\rfloor$. Each vector stores its sum up to $t$ and takes part in both halves. The weights become $c_X/2$ and $2c_Y$.
\item \emph{Pivot.} Otherwise order $Y$ by the number of pluses. Consider the copies with at most $\frac34|Y|$ copies before them and at most $\frac34|Y|$ after them. Among these take as pivot $p$ the one that is comparable with the most copies. Sort as in Lemma~\ref{lem:sort}. This gives three subproblems:
 \begin{itemize}
 \item the $x^+$ and the $y_J$ with $y<p$,
 \item the $x^-$ and the $y_I$ with $y>p$,
 \item all $x$ and the $y$ that are not comparable with $p$, in their original form.
 \end{itemize}
 Each $x$ stores $c(x)$ and takes part in all three. Each $y$ takes part in one, or is equal to $p$, and stores which case applies. If $m_1,m_2$ are the numbers of $y<p$ and $y>p$, put $\lambda_1=\max(\frac14,m_1/|Y|)$ and $\lambda_2=1-\lambda_1$. The $i$th subproblem gets the weights $\lambda_ic_X$ and $c_Y/\lambda_i$, for $i=1,2$. The third one keeps $c_X$ and $c_Y$.
\end{enumerate}
Subproblems with an empty family are omitted. For $\ell=1$ the first rule always applies. The condition~\eqref{eq:star} holds in all subproblems, by Lemma~\ref{lem:sort}.

A label lists what its vector stores in all its subproblems, each with the name of the subproblem. From two labels the decoder finds the common subproblems, and computes $M(x,y)$ by~\eqref{eq:pivot} and~\eqref{eq:cut}. In each subproblem the total number of stored values is $O(|X|+|Y|)$. This is clear for rules 2 and 3, and for rule 1 it follows from the next lemma.

\begin{lemma}\label{lem:few}
A family of sign vectors of length $\ell$ with~\eqref{eq:star} has at most $\ell^3+1$ different members.
\end{lemma}
\begin{proof}
No four coordinates show all $16$ patterns, since \s{+-+-} and \s{-+-+} differ by three sign changes. So the VC dimension is at most three, and the Sauer--Shelah lemma~\cite{Sau72,She72} gives at most $\sum_{i\le3}\binom\ell i\le\ell^3+1$ vectors.
\end{proof}

\subsection{The average label}\label{sec:count}

For a subproblem that is not a table let
\[ W(X)=c_X|X|^2+KS(X),\qquad W(Y)=c_Y|Y|^2+KS(Y). \]

\begin{lemma}\label{lem:W}
All weights are between $\frac14$ and $4$, and the recursion has depth at most $L/8$. For each of the two families we have:
\begin{enumerate}[label=(\alph*)]
\item The sum of $W$ over the two halves of a cut, or over the first two subproblems of a pivot, is at most $1+3/L$ times its value before.
\item In the third subproblem of a pivot, $W(X)$ does not change, and $W(Y)$ falls at least by a factor of $L^{12}$.
\end{enumerate}
\end{lemma}
\begin{proof}
Write $m=|Y|$. At a pivot there are at least $m/2$ candidates. All $y<p$ come before $p$ in the order and all $y>p$ after it, so $m_1,m_2\le\frac34m$. Hence $\lambda_1,\lambda_2\in[\frac14,\frac34]$ and $m_i\le\lambda_im$. As $\frac14\le c_Y\le1\le c_X\le4$, all new weights are in $[\frac14,4]$.

(a) The sum of $S$ does not increase, for $X$ by Lemma~\ref{lem:sort}, and for $Y$ since two members are in at most one of the two subproblems of a pivot. The sum of $c_X|X|^2$ is the same as before, for a cut and for a pivot. For $Y$ at a pivot, $\sum_i(c_Y/\lambda_i)m_i^2\le\sum_ic_Y\lambda_im^2=c_Ym^2$. For $Y$ at a cut, $c_Ym^2$ becomes $4c_Ym^2$, and the increase is at most $3m^2\le3KS(Y)/L\le3W(Y)/L$.

(b) Let $t$ be the number of $y$ that are not comparable with $p$. Each pair of vectors that are not comparable has a sign change. By averaging over the candidates, $t\le S(Y)/(m/2)$. By~\eqref{eq:star} these $t$ copies have at most $2t^2$ sign changes, and $S(Y)<Lm^2/K$. So their $W$ is at most
\[ c_Yt^2+2Kt^2\le3Kt^2\le\frac{12KS(Y)^2}{m^2}\le12L\,S(Y)\le\frac{12L}K\,W(Y)=L^{-12}\,W(Y). \]

\emph{Depth.} A cut reduces $\ell$ at least by a factor of $\frac23$. At a pivot each subproblem has at most $\frac34m$ copies of $Y$, as also $t\le2Lm/K$. So the product $\ell|X||Y|$, which is at most $(k+N)^3$ at first, falls at least by a factor of $\frac34$ in each step. The depth is at most $1+3\log_{4/3}(k+N)\le L/8$.
\end{proof}

\begin{lemma}\label{lem:avg}
For any numbers of copies, $N$ in total, the average length of the labels is at most $\sqrt k\,\log^{O(1)}(k+N)$.
\end{lemma}
\begin{proof}
For a subproblem that is not a table let $A=W(X)$ and $B=W(Y)$, and $\Phi(\ell,A,B)=\ell^{1/2}A^{5/12}B^{1/12}$. We have $|X|\le\ell^3|Y|$, so $|X|=|X|^{5/6}|X|^{1/6}\le\ell^{1/2}|X|^{5/6}|Y|^{1/6}\le2\,\Phi(\ell,A,B)$, as $A\ge|X|^2/4$ and $B\ge|Y|^2/4$. In the same way $|Y|\le2\,\Phi(\ell,B,A)$.

Consider the sum of $\Phi(\ell,A,B)+\Phi(\ell,B,A)$ over all subproblems of one depth. For the two halves of a cut and for the first two subproblems of a pivot, the lengths add up to at most $\ell$. The exponents $\frac12,\frac5{12},\frac1{12}$ add up to one. So by H\"older's inequality and Lemma~\ref{lem:W}(a), their $\Phi$ add up to at most $(1+3/L)^{1/2}$ times the value before. For the third subproblem of a pivot, $\Phi$ falls at least by a factor of $L$ by Lemma~\ref{lem:W}(b). Altogether the sum grows at most by a factor of $(1+3/L)^{1/2}+1/L\le1+3/L$ from one depth to the next, and so by a constant factor over all $L/8$ depths.

At the beginning $A,B\le3KN^2$ by~\eqref{eq:star}. So the subproblems of each depth have $O(N\sqrt{kK})$ copies together. This includes the tables, as each subproblem leads to at most three others. Over all depths there are $O(LN\sqrt{kK})$ stored values. They and the names of the subproblems have $O(L)$ bits, and $K$ and $L$ are polylogarithmic in $k+N$.
\end{proof}

\subsection{From the average to all labels}

\begin{proof}[Proof of Theorem~\ref{thm:signs}]
Let $n_0=|X|+|Y|\le2(k^3+1)$ be the number of vectors, and $R=4\lceil\log_2(2n_0)\rceil=O(\log k)$. Start with one copy of each vector. In each of $R$ rounds, construct the labels for the current copies, and let $\mu$ be their average length. If a vector has a copy with a label of length at most $8\mu$, it keeps this label together with the number of the round. Otherwise its number of copies is doubled. There are never more than $2^Rn_0=k^{O(1)}$ copies, so always $\mu=\Ot(\sqrt k)$.

In each round at most one eighth of the copies have labels longer than $8\mu$. So the number of copies grows at most by a factor of $\frac98$ per round. If a vector is doubled in $f$ rounds, then
\[ 2^f\le n_0\,(9/8)^R<2^{R/4}\cdot2^{R/4}=2^{R/2}. \]
So each vector keeps a label in more than half of the rounds. Any two vectors $x\in X$ and $y\in Y$ keep labels in a common round, and these two labels give $M(x,y)$. Each vector stores $O(\log k)$ labels of length $\Ot(\sqrt k)$. The recursion has polynomially many subproblems, so the construction takes polynomial time.
\end{proof}

\section{Removing the logarithms: from paths to integer vectors}\label{sec:vec}

The rest of the paper proves Theorem~\ref{thm:opt}. From now on all logarithms are binary, and $\varepsilon=1/200$.

Let $c_1,\dots,c_d$ be positive integers with sum $K$, and let $X,Y$ be finite families of integer vectors with $0\le x_i,y_i\le c_i$, both with~\eqref{eq:star}. Put
\[ M^-(x,y)=\min_{0\le i\le d}\bigl(\pref_x(i)-\pref_y(i)\bigr),\qquad Q=(d^2/K)^{1/3}. \]

\begin{theorem}\label{thm:vec}
The members of $X$ and $Y$ have labels of $O\bigl((dK)^{1/3}\min\{Q,1/Q\}^{\varepsilon}\bigr)$ bits from which a fixed decoder computes $M^-(x,y)$ for all $x\in X$ and $y\in Y$.
\end{theorem}

Before the proof we show that this is enough. Take a piece with $m$ vertices and one of its paths $P$, and use the disk $S$, the sets $E_i^\sigma$ and the intervals of Section~\ref{sec:path}, for $L=1$ and $w=0$. Now we split the intervals until their length is less than four, and then store all distances. Consider a split of $[s,t]$ of length $\ell$ at $i$, a vertex $u$ on the left, and the minimum of $f(j)+g(j)$ over $J=[i,t]$. Let $y_1z_1,\dots,y_pz_p$ be the edges of $E_i^\sigma$ with $z_a$ on the right, so $p=O(m/\ell)$. In Section~\ref{sec:path}, $u$ stores the numbers $d_S(u,y_a)$. Now we replace them by smaller ones.

Let $R$ be the subgraph of all vertices on the right, and $C(a,j)=d_R(z_a,q_j^\sigma)$. It is connected, since with $z$ it contains a shortest path from $z$ to $q_i^\sigma$. So is the left side, for the same reason. Hence all $z_a$ and the $q_j^\sigma$ with $j\in J$ are on one face of $R$, and we can number the edges such that two paths in $R$ from $z_a$ to $q_{j'}^\sigma$ and from $z_{a+1}$ to $q_j^\sigma$ always meet if $j<j'$. Exchanging their ends shows that $D_a(j)=C(a+1,j)-C(a,j)$ is nonincreasing in $j$. (If a vertex occurs several times as $z_a$, hang a new vertex on each occurrence.) Following Shalunov~\cite{Sha27}, let
\[ A_f(a)=\max_{j\in J}\{f(j)-C(a,j)\},\qquad B_g(a)=\min_{j\in J}\{g(j)+C(a,j)\}. \]
After its last edge in $E_i^\sigma$, a shortest path from $u$ to $q_j^\sigma$ stays in $R$. So $f(j)=\min_a\{d_S(u,y_a)+1+C(a,j)\}$. Clearly $A_f(a)\le d_S(u,y_a)+1$ and $A_f(a)+C(a,j)\ge f(j)$. Therefore also $f(j)=\min_a\{A_f(a)+C(a,j)\}$, and
\begin{equation}\label{eq:transfer}
 \min_{j\in J}\{f(j)+g(j)\}=\min_a\{A_f(a)+B_g(a)\}.
\end{equation}

\begin{lemma}\label{lem:transfer}
The steps $A_f(a+1)-A_f(a)$ for the different $u$ satisfy~\eqref{eq:star}, and so do the steps $B_g(a)-B_g(a+1)$ for the different $v$. All these steps lie in $[-D_a(i),-D_a(t)]$.
\end{lemma}
\begin{proof}
Let $j_a(f)$ be the first $j$ that attains $A_f(a)$. It is nondecreasing in $a$, since from $a$ to $a+1$ we add the nondecreasing function $-D_a$. Suppose that $A_f-A_{f'}$ increases from $a$ to $a+1$, and let $j=j_a(f')$ and $j'=j_{a+1}(f)$. Then
\[ -D_a(j)\le A_{f'}(a+1)-A_{f'}(a)<A_f(a+1)-A_f(a)\le-D_a(j'), \]
so $j<j'$. Also $(f-f')(j)\le(A_f-A_{f'})(a)<(A_f-A_{f'})(a+1)\le(f-f')(j')$. So $f-f'$ has an increasing step between $j$ and $j'$. For a decrease exchange $f$ and $f'$. If increases and decreases alternate, then the intervals $[j,j']$ that we get follow each other, since the end of one and the start of the next are $j_a(f)$ and $j_{a'}(f)$ for the same $f$ and some $a\le a'$. So there are at most as many sign changes as in the steps of $f-f'$. For $B_g$ use $B_g=-A_{-g}$. The last claim follows from the first and last term in the display.
\end{proof}

Add $D_a(i)$ to all these steps, and leave out the $a$ with $D_a(i)=D_a(t)$. We get integer vectors as in Theorem~\ref{thm:vec}, and by~\eqref{eq:transfer} the minimum we want is $A_f(1)+B_g(1)+M^-(x,y)$. Here $d<p=O(m/\ell)$ and
\[ K=\sum_a(D_a(i)-D_a(t))=C(p,i)-C(p,t)-C(1,i)+C(1,t)\le2\ell. \]
The bound in Theorem~\ref{thm:vec} increases with $d$ and with $K$. So this split costs
\[ O\bigl(m^{1/3}\min\{\ell/m^{2/3},m^{2/3}/\ell\}^{\varepsilon}\bigr) \]
bits, and $O(\log m)$ bits for $A_f(1)$, $B_g(1)$ and the split itself. The lengths $\ell$ of the intervals of a vertex decrease geometrically, so the sum is $O(m^{1/3})$. The other cases of a split are symmetric. As in Section~\ref{sec:dist}, the sum over all pieces that contain a vertex is $O(n^{1/3})$. This proves Theorem~\ref{thm:opt}, apart from Theorem~\ref{thm:vec}.

\section{Ranks}\label{sec:ranks}

Divide the coordinates $1,\dots,d$ into $T$ consecutive nonempty \emph{blocks}, and call $1,\dots,T$ the \emph{times}. Intervals $J$ are intervals of times, and $|J|$ is the number of times in $J$.

Order $Y$ lexicographically, and then sort it stably by the entry $y_1$, then by $y_2$, and so on. The result after coordinate $i$ is the \emph{order at $i$}. Two vectors change their order only if their difference has a new sign, so at most twice. Give the vectors nonnegative masses. The \emph{rank} of $y$ at $i$ is the mass of all vectors before $y$ in the order at $i$, plus half the mass of $y$. Let $V_y(J)$ be the sum of the absolute changes of the rank of $y$ in the blocks of $J$. Over all times this is at most twice the total mass, as each vector is passed at most twice. We use the same notation for $X$.

\paragraph{Averages.}
If nonnegative numbers at the times $1,\dots,T$ have sum $M$, then at most $3M/s$ times are in an interval $J$ in which the average is more than $s$. Indeed, choose such intervals greedily, longest first, each disjoint from those before. They have total length at most $M/s$, and enlarged three times they cover all others. So if the total mass is $O(T)$, then
\begin{equation}\label{eq:maximal}
 V_y(J)\le s|J|\text{ for all }J\ni t,\quad\text{for all but }O(T/s)\text{ times }t.
\end{equation}

Many quantities can be bounded on average over $y$. The next lemma turns this into a bound for all $y$, if the masses are the weights of the average.

\begin{lemma}\label{lem:kkm}
For $y\in Y$ let $F_y\ge0$ be a continuous function of the probability vector $p$ on $Y$. If $\sum_yp_yF_y(p)\le A$ for all $p$, then there is a $p$ with $F_y(p)\le A$ for all $y$.
\end{lemma}
\begin{proof}
The sets $\{p:F_y(p)\le A\}$ are closed. If $p$ is zero outside of $Y'\subseteq Y$, then $F_y(p)\le A$ for some $y\in Y'$. So by the theorem of Knaster, Kuratowski and Mazurkiewicz~\cite{KKM29} these sets intersect.
\end{proof}

We will apply this to numbers of times $t$ with some property that depends on $p$ by inequalities between continuous functions. These numbers are not continuous. But we can count a time by a factor between $0$ and $1$ that is $1$ if the inequalities hold, $0$ if they fail even after changing the constants by a factor of two, and continuous in $p$. The bounds on the average do not change, up to constants. We do this without mentioning it again, and also for sums of masses over all vectors with such a property.

\paragraph{Marks.}
Put \emph{marks} with nonnegative weights into the blocks. A mark is either at a fixed place in the order at some coordinate, and then its rank is the mass before it, or it is on a vector $z$ at the start of a block, and then it has the rank of $z$. The distance of a mark from $y$ is the difference of their ranks at this coordinate, or half the mass of $y$ if the mark is on $y$ itself. For $b,\gamma>0$ we say that $t$ is \emph{crowded} for $y$ if there is an interval $J\ni t$ with $V_y(J)\le b|J|$ such that the marks in $J$ with distance at most $10b|J|$ from $y$ have weight more than $\gamma b|J|^2$.

\begin{lemma}\label{lem:marks}
Let $p$ be a probability vector and $0<\mu\le1$, and let each $y$ have at least the mass $\mu Tp_y$. Let $n_y$ be the number of crowded times for $y$, and $M$ the total weight of the marks. Then $\sum_yp_yn_y=O\bigl(M/(\mu\gamma T)\bigr)$.
\end{lemma}
\begin{proof}
Draw times and ranks as the two coordinates of a plane. If $t$ is crowded for $y$, let $J$ be as above, and consider the rectangle that consists of the times in $J$ and the ranks at distance at most $11b|J|$ from that of $y$ at the start of $t$. It contains all marks that we count for $J$, as $V_y(J)\le b|J|$. Choose such rectangles greedily, largest first, each disjoint from those before. Each has area at most $22b|J|^2$ and marks of weight more than $\gamma b|J|^2$, so their total area is $O(M/\gamma)$. Enlarged three times they cover all others. On the other hand, the rectangle for $y$ and $t$ contains the time $t$ and all ranks that $y$ occupies at its start, as half the mass of $y$ is at most $10b|J|$. These sets have area at least $\mu Tp_y$ and are disjoint for different pairs $(y,t)$. So $\sum_y\mu Tp_yn_y=O(M/\gamma)$.
\end{proof}

\paragraph{Scales.}
Put $\rho=K/T^2$. For each coordinate $i$ and each $j$ with $1\le j\le c_i$ put a mark of weight one into the order at $i$, between the vectors with $y_i<j$ and those with $y_i\ge j$. We call these $K=\rho T^2$ marks \emph{thresholds}. The number of thresholds between two vectors at $i$ is the difference of their entries. Fix $\alpha=0.999$, and for each power of two $s$ a list of boundedly many numbers $b\ge s$.

\begin{lemma}\label{lem:scales}
There are masses of total $T$, and powers of two $s_y(t)\ge1$ with $\sum_ts_y(t)^\alpha=O(T)$ for every $y$, such that for each power of two $s\ge s_y(t)$, each $b$ on its list and each interval $J\ni t$ we have $V_y(J)\le s|J|$, and $J$ has $O(\rho sb|J|^2)$ thresholds with distance at most $10b|J|$ from $y$.
\end{lemma}
\begin{proof}
Give $y$ the mass $Tp_y$. By Lemma~\ref{lem:marks} with $\mu=1$ and $\gamma=\rho s$, on average only $O(T/s)$ times are crowded for $y$, $b$ and $s$. So the sum of $s^\alpha$ times this number over all $s$ and $b$ is $O(T)$ on average. By Lemma~\ref{lem:kkm} there is a $p$ for which it is $O(T)$ for every $y$. Let $s_y(t)$ be twice the largest $s$ such that $t$ is crowded for $s$ and some $b$, or $V_y(J)>s|J|$ for some $J\ni t$. If there is none, let $s_y(t)=1$. By~\eqref{eq:maximal} the second reason adds $O(\sum_ss^\alpha T/s)=O(T)$ to the sum.
\end{proof}

We call $s_y(t)$ the \emph{scale} of $y$ at $t$. For an interval $I$ let $s_y(I)=\min_{t\in I}s_y(t)$. Take vectors $y$ with $s_y(I)\le s$, whose ranks at the start of $I$ are in an interval of length $b|I|$, with $b$ on the list of $s$. We call them a \emph{bin} of width $b|I|$. Then
\begin{equation}\label{eq:range}
 \sum_{i\text{ in }I'}(\max y_i-\min y_i)=O(\rho sb|I|^2)
\end{equation}
for $I'=I$ and for each interval $I'\supseteq I$ of length $2|I|$, where the maximum and minimum are over the bin. Indeed, all ranks in the bin change by at most $2s|I|$ in $I'$. So a threshold between two of its members has distance at most $5b|I|$ from each member.

\section{Approximate minima}\label{sec:tree}

In this section we prove Theorem~\ref{thm:vec} for $Q\le1$. We minimize over $1\le i\le d$ only, and compare with the value $0$ at $i=0$ at the end. The \emph{winner} of $x$ and $y$ is the smallest $i\ge1$ that attains the minimum, and its block is their \emph{winning time}.

\begin{lemma}\label{lem:winner}
Let $i$ be the winner of $x$ and $y$, and $i'$ the winner of $x$ and $y'$. If $i<i'$, then $y$ is before $y'$ in the order at some $h$ with $i<h\le i'$. So its rank is smaller there, for all masses.
\end{lemma}
\begin{proof}
From $i$ to $i'$ the prefix sum of $y$ grows by at most as much as that of $x$, and that of $y'$ by more. So $y_h<y'_h$ for some $h$.
\end{proof}

So when the winning time moves to the right, the rank of the winning $y$ goes down at most by the changes of the ranks themselves. This is how we count bins.

\begin{lemma}\label{lem:bins}
Let the total mass be $O(T)$. Take at most $N$ disjoint intervals $I$, and for each of them some of the bins of width $B$ at its start. Let each of these bins contain a $y$ whose winning time with $x$ is in $I$, and with $V_y(J)\le s|J|$ for all $J\supseteq I$, where $s\ge1$. Then there are $O(N+Ts/B)$ of these bins, and $O(N+Ts/B)$ bits are enough to list them.
\end{lemma}
\begin{proof}
Order the bins by time, and for each interval by rank. Consider the last bin of one interval and the first of the next, with $y$ and $y'$ as above, and let $J$ be the smallest interval that contains both intervals. By Lemma~\ref{lem:winner} the rank goes down from the first bin to the second by at most $V_y(J)+V_{y'}(J)\le2s|J|$. Each time is in at most two of these $J$. So all steps down together are $O(Ts/B+N)$ bins. The steps up are at most $O(T/B)$ more, and each further bin of an interval is a step up. We list the differences in unary.
\end{proof}

\paragraph{Keys.}
If we replace $(x,y)$ by $(c-y,c-x)$, then $M^-$ and the winner do not change, and the two families are exchanged. So in the following we describe only what is stored for pairs for which $y$ has the smaller scale, and do the same with the families exchanged.

Let $T$ be a power of two, and consider the binary tree of intervals of times. Apply Lemma~\ref{lem:scales} to both families. At a node $I$ let $s=s_y(I)\le s_x(I)$. The \emph{key} of $y$ consists of $s$ and its bin of width $s^2|I|$. The vector $x$ lists all keys at $I$ of vectors $y'$ with winning time in $I$ and $s_{y'}(I)\le s_x(I)$, and chooses one such $y'$ for each key. Let $i_0$ be the last index before $I$. For the key of $y$ let
\[ R_I=\min_{i\in I}(\pref_x(i)-\pref_{y'}(i))+\pref_{y'}(i_0)-\pref_y(i_0). \]
This is the difference of one number known to $x$ and one number known to $y$. We compare it with $L_I=\min_{i\in I}(\pref_x(i)-\pref_y(i))$. Let $I'$ be the parent of $I$, or $I'=I$ for the root. By~\eqref{eq:range}, the sums of $y$ and of $y'$ between $i_0$ and any index in $I'$ differ by $O(\rho s^3|I|^2)$. The minimum for $x$ and $y'$ is attained in $I$. So
\begin{equation}\label{eq:lift}
 |R_I-L_I|=O(\rho s^3|I|^2)\quad\text{and}\quad|R_I-L_{I'}|=O(\rho s^3|I|^2).
\end{equation}

\paragraph{Remainders.}
We store the two parts of $R_I$ only modulo $C\max(1,\rho)s^3|I|^2$, for a large constant $C$. The decoder goes down the tree from the root. If it knows $R_{I'}$, then by~\eqref{eq:lift} for $I'$ and $I$ it knows $R_I$ up to an error of less than half the modulus, as the smaller of the two scales does not decrease from $I'$ to $I$. So the remainder gives $R_I$. At the root, $|R_I|=O(K)$, and we start with $0$. If $x$ does not have the key of $y$ at some node, the decoder ignores this node and all nodes below it. This does not happen on the way to the winning time. So the decoder reaches the winning time, and it knows $R_I$ for all nodes that it reaches.

\paragraph{Length.}
Each vector stores its scales at all nodes. By Lemma~\ref{lem:bins} with $B=s^2|I|$, the number of keys of $x$ with scale $s$ at nodes of length $b_0$ is $O(N+T/(sb_0))$, where $N$ is the number of such nodes $I$ with $s_x(I)\ge s$. Each key needs $O(\log(2+\rho)+\log(sb_0))$ bits. All this is at most $O(\log(2+\rho))$ times
\[ \sum_I|I|^\alpha s_x(I)^\alpha+\sum_{b_0,s}\frac T{(sb_0)^\alpha}\le\sum_{b_0}b_0^{\alpha-1}\sum_ts_x(t)^\alpha+O(T)=O(T), \]
where $b_0$ and $s$ are powers of two. The keys of $y$ itself are listed in unary for each $b_0$ and $s$, and take $O(T)$ bits, since the rank of $y$ changes by $O(T)$. So the labels have $O(T\log(2+\rho))$ bits.

\begin{proof}[Proof of Theorem~\ref{thm:vec} for $Q\le1$]
Add coordinates with $c_i=0$ until their number $T<2d$ is a power of two, and let each block be one coordinate. At a leaf the value $\pref_x(i)-\pref_y(i)$ is $L_I$. By~\eqref{eq:lift} the remainders of $\pref_x(i)$ and $\pref_y(i)$ modulo $C\max(1,\rho)s^3$ are enough to find it from $R_I$. The decoder returns the least of these values and $0$. As $\rho\le K/d^2=Q^{-3}$, this takes $O(d\log(2+Q^{-3}))$ bits, and $d=(dK)^{1/3}Q$. The numbers $d$ and $K$ have $O(\log K)=O(d\log(2+K/d^2))$ bits.
\end{proof}

\section{Exact minima in a block}\label{sec:block}

If $d$ is larger than $\sqrt K$, we use blocks with several coordinates. Then we also need the exact minimum in the block of the winner.

\begin{lemma}\label{lem:payload}
Consider a block with $q$ coordinates and a set $B\subseteq Y$, and let $H$ be the sum of $\max_{y\in B}y_i-\min_{y\in B}y_i$ over the block. There are labels for all $y\in B$ and $x\in X$ that give the minimum of $\pref_x(i)-\pref_y(i)$ over the block, up to a constant number of integers that $x$ and $y$ store separately, with
\[ O(q\log(2+H))\text{ bits},\quad\text{and also with}\quad O(1)+\Ot(\sqrt H)\text{ bits}. \]
\end{lemma}
\begin{proof}
\emph{First bound.} Count prefix sums from the start of the block. Let $z_i=\min_{y\in B}y_i$, and let $\nu$ be the minimum of $\pref_x(i)-\pref_z(i)$. Here $x$ stores $\min\{\pref_x(i)-\pref_z(i)-\nu,\,H+1\}$ for all $i$, and $y$ stores $\pref_y(i)-\pref_z(i)\in[0,H]$. The minimum of the differences is the answer minus $\nu$. Indeed, it is at most zero, so the places with $H+1$ do not matter.

\emph{Second bound.} The first index of the block needs only separate integers. We measure from there, so that the prefix sum $0$ is included. By the next lemma we may assume that the $c_i$ have sum $H$. Replace $x_i$ by $x_i$ signs \s{+} followed by $c_i-x_i$ signs \s{-}, and $y_i$ by $y_i$ signs \s{-} followed by $c_i-y_i$ signs \s{+}. For each $i$ the sums of both are monotone, and change by $2(x_i-y_i)$. So twice the minimum is that of Theorem~\ref{thm:signs} for vectors of length $H$, and~\eqref{eq:star} holds.
\end{proof}

\begin{lemma}[{\cite[Lemma~7]{Sha27}}]\label{lem:project}
With $B$ and $H$ as above, there are vectors $\tilde x$ for $x\in X$ and $\tilde y$ for $y\in B$, with the same number of coordinates and with bounds $\tilde c_i$ of sum $H$, and numbers $\omega(x)$, such that $M^-(x,y)=\omega(x)+M^-(\tilde x,\tilde y)$ over the block. Both families still satisfy~\eqref{eq:star}, and $x\le x'$ implies $\tilde x\le\tilde x'$.
\end{lemma}
\begin{proof}
Write the entries as signs as above. For each $i$ the first $\min_By_i$ signs are \s{-} for all $y\in B$, and the last $c_i-\max_By_i$ are \s{+}. We call them \emph{fixed}. The others are $H$ in total. As in Section~\ref{sec:signs}, move the fixed minuses to the front by exchanging neighbors, and then the fixed pluses to the end. In each exchange replace $(\s{-},\s{+})$ by $(\s{+},\s{-})$ in all $x$. Before an exchange no $y$ has $(\s{-},\s{+})$ at these two positions, as there is a fixed minus on the right or a fixed plus on the left. Afterwards no $x$ has it. So the minimum does not change.

Now the minimum is attained after the fixed minuses, where we get $\omega(x)$, and before the fixed pluses. In each $x$ the other signs of each $i$ still are pluses followed by minuses, since this remains true if one sign passes through them. So they are given by the number $\tilde x_i$ of pluses, and $\tilde y_i=y_i-\min_By_i$. Sorting pairs keeps the order of vectors, and does not add sign changes by the proof of Lemma~\ref{lem:sort}.
\end{proof}

\section{More coordinates}\label{sec:many}

Now we prove Theorem~\ref{thm:vec} for $Q>1$. If $Q$ is bounded, the labels of Section~\ref{sec:tree} are good enough. So let $Q$ be large. We use a power of two $T$ of order $d/Q^{1.005}=(dK)^{1/3}Q^{-\varepsilon}$, and blocks with $q=O(Q^{1.005})$ coordinates. So we want labels of $O(T)$ bits. Here $\rho=K/T^2$ is of order $Q^{-0.99}$. The labels of Section~\ref{sec:tree} have $O(T)$ bits. What is missing are the exact minima in the blocks.

Logarithms from now on are logarithms of numbers that are polynomial in $Q$, and always there is a factor $Q^{-0.001}$ to spare. So we write $f\lesssim g$ for $f\le g\log^{O(1)}Q$. All powers of $Q$ are rounded to powers of two.

\paragraph{Why only one scale is difficult.}
Let $s$ be the smaller scale of $x$ and $y$ at their winning time. Use the bins of width $s^2$ from Section~\ref{sec:tree}. By~\eqref{eq:range} they have $H=O(\rho s^3)$. For each of its keys at a leaf, $x$ stores a label from Lemma~\ref{lem:payload}, and so does $y$ for its own bin. The separate integers are stored modulo a multiple of $s^3$, as before. If $s\le Q^{0.985}$, this takes $\lesssim 1+\sqrt{\rho s^3}$ bits, and if $s\ge Q^{1.01}$, it takes $O(Q^{1.005}\log s)$ bits. Both are $O(s^\alpha)$, so the sums are $O(T)$ as in Section~\ref{sec:tree}. It remains to consider the case in between. Let $h=Q^{1.01}$.

By symmetry let $y$ be the one with the smaller scale. We say that $t$ is \emph{critical} for $y$ if $Q^{0.985}\le s_y(t)\le h$, and \emph{active} for $x$ if $s_x(t)>Q^{1.25}$. By Lemma~\ref{lem:scales} there are only
\begin{equation}\label{eq:few}
 O(T/Q^{0.984})\text{ critical times for }y,\quad\text{and}\quad O(T/Q^{1.24})\text{ active times for }x.
\end{equation}
All separate integers below are stored modulo a multiple of $h^3$, so they take $O(\log Q)$ bits each. We use the following numbers.
\begin{center}\small
\begin{tabular}{c@{\qquad}c@{\qquad}c@{\qquad}c@{\qquad}c@{\qquad}c@{\qquad}c@{\qquad}c@{\qquad}c@{\qquad}c}
$U$&$v$&$g_0$&$W$&$W_*$&$H_0$&$\mu$&$\gamma$&$\omega$&$\kappa$\\[2pt]
$Q^{0.07}$&$Q^{0.95}$&$Q^{1.10}$&$Q^{1.94}$&$Q^{2.02}$&$Q^{1.85}$&$Q^{-0.21}$&$Q^{-0.32}$&$Q^{1.82}$&$Q^{-0.24}$
\end{tabular}
\end{center}
In Lemma~\ref{lem:scales} the lists contain $s^2$ for all $s$, the widths $W$ and $W_*$ for $s=h$, the width $Q^{1.5}$ for $s=Q^{1.25}$, and $Q^{0.47}$ for $s=U$.

\subsection{Two tables and a comparison}\label{sec:tables}

\paragraph{Ordinary bins.}
At each critical time $y$ stores a label of Lemma~\ref{lem:payload} for its bin of width $W$, among all vectors for which $t$ is critical. We call these bins \emph{ordinary}. They have $H=O(\rho hW)=O(Q^{1.96})$, so this takes $\lesssim Q^{0.98}$ bits for each critical time, and together $\lesssim TQ^{0.98-0.984}$ bits. So $x$ can store labels for $O(T/Q^{0.984})$ ordinary bins. If $H\le H_0$, we call the bin \emph{small}, and the labels have only $\lesssim Q^{0.925}$ bits. Otherwise it is \emph{large}.

\paragraph{Exceptions.}
At each active time $x$ also stores labels for all bins of width $W_*$ that contain a $y$ for which $t$ is critical and the winning time. By Lemma~\ref{lem:bins} there are $O(T/Q^{1.24}+Th/W_*)=O(T/Q^{1.01})$ of them, and the first bound of Lemma~\ref{lem:payload} gives $\lesssim Q^{1.005}$ bits for each. So $y$ can also afford labels for its bins of width $W_*$ at $O(T/Q^{1.01})$ critical times. We say that $y$ makes an \emph{exception} at these times. Then all pairs are settled for which such a time is the winning time and is active for $x$.

\paragraph{How long a large scale lasts.}
For $x$ consider all times with scale more than $U$, and all times with distance at most $g_0$ from an active time. Let $a_x(t)$ be the length of the maximal interval of such times that contains $t$, and $0$ if there is none. By Lemma~\ref{lem:scales} these intervals have total length
\begin{equation}\label{eq:xlong}
 O(T/U^\alpha+g_0T/Q^{1.24})=O(T/Q^{0.06}).
\end{equation}
For $y$ let $\Theta_y$ be the set of times that are in an interval $J$ with $V_y(J)>v|J|$. By~\eqref{eq:maximal} it has $O(T/v)$ elements. Let $a_y(t)$ be the length of the maximal interval of $\Theta_y$ that contains $t$, and $0$ if $t\notin\Theta_y$. So for all intervals $J\ni t$,
\begin{equation}\label{eq:slow}
 V_x(J)\le U|J|\ \text{ if }|J|>a_x(t),\qquad V_y(J)\le v|J|\ \text{ if }|J|>a_y(t).
\end{equation}
Let $t$ be the winning time of $x$ and $y$, critical for $y$, with $s_y(t)\le s_x(t)$.

\emph{Case 1: $a_y(t)\le a_x(t)$.} Here $x$ stores labels for the ordinary bins that contain such a $y$. We count them as in Lemma~\ref{lem:bins}. Consider two consecutive times $t,t'$ with $y,y'$, and the interval $J$ from $t$ to $t'$. If $|J|>a_y(t)$ and $|J|>a_{y'}(t')$, then the rank goes down by at most $2v|J|$. Otherwise $|J|$ is at most the length of an interval of~\eqref{eq:xlong} that meets $J$. These $J$ have total length $O(T/Q^{0.06})$, and the rank goes down by at most $2h|J|$. So there are
\[ O\Bigl(\frac T{Q^{0.984}}+\frac TW\Bigl(v+\frac h{Q^{0.06}}\Bigr)\Bigr)=O\Bigl(\frac T{Q^{0.984}}\Bigr)\quad\text{bins.} \]

\emph{Case 2: $a_y(t)>a_x(t)$, and $t$ is not active for $x$.} We exchange the roles. Now $y$ stores labels for bins of width $Q^{1.5}$ that contain $x$, among the vectors of scale at most $Q^{1.25}$ at $t$. They have $H=O(\rho Q^{1.25+1.5})=O(Q^{1.76})$. We count as before, with $U$ in place of $v$, and with $\Theta_y$ in place of~\eqref{eq:xlong}. There are
\[ O\Bigl(\frac T{Q^{0.984}}+\frac T{Q^{1.5}}\Bigl(U+\frac{Q^{1.25}}v\Bigr)\Bigr)=O\Bigl(\frac T{Q^{0.984}}\Bigr)\quad\text{bins, with $\lesssim Q^{0.88}$ bits for each.} \]
The same holds for the bins that $x$ stores, one for each time with scale at least $Q^{0.985}$.

\emph{Case 3: $a_y(t)>a_x(t)$, and $t$ is active for $x$.} This case remains. Here $a_x(t)\ge g_0$. By Lemma~\ref{lem:bins} and~\eqref{eq:few} there are $O(T/Q^{1.24}+Th/W)=O(T/Q^{0.93})$ ordinary bins that contain such a $y$. So $x$ can list all of them, and store the labels of the small ones, as $0.925<0.93$. For large bins this is too much by a small power of $Q$.

\subsection{Pairs in long intervals}\label{sec:assigned}

Suppose that we \emph{assign} some pairs of Case~3 to intervals $I$ of the binary tree that contain the winning time $t$, and with $|I|>a_x(t)$. Each vector stores the intervals of its pairs. Let $n_x(I)$ be the number of winning times of the pairs of $x$ assigned to $I$.

\begin{lemma}\label{lem:assigned}
The assigned pairs can be settled with $O(T)$ bits for each vector if
\begin{itemize}
\item for each $x$ we have $\sum_I|I|=O(T)$ and $\sum_In_x(I)=O(T/Q^{1.10})$,
\item for each $y$ the intervals form two families of disjoint intervals, with $\sum_I|I|=O(T/Q^{0.4})$.
\end{itemize}
\end{lemma}
\begin{proof}
\emph{Bins for $x$.} In an interval $I$ with $|I|>a_x(t)$ there is a time at which $x$ has scale at most $U$. For each $I$ divide these $x$ into bins $A$ of width $Q^{0.47}|I|$. By~\eqref{eq:range} the ranges of their entries in $I$ add up to $O(\rho UQ^{0.47}|I|^2)=O(Q^{-0.44}|I|^2)$. We say that $y$ \emph{serves} $A$ if a pair of $y$ and some $x\in A$ is assigned to $I$. Then for each $y$
\begin{equation}\label{eq:served}
 \sum_I|I|\cdot\#\{A\text{ served in }I\}=O\Bigl(\sum_I|I|+\frac{TU}{Q^{0.47}}\Bigr)=O(T/Q^{0.4}).
\end{equation}
To see this, take one of the two families and repeat the proof of Lemma~\ref{lem:bins} with the roles exchanged, and with $Q^{0.47}$ as the unit for ranks. Between consecutive intervals the ranks go down by at most $2U$ times the length of the interval that they span, and rounding costs $|I|$ units. Each further bin in $I$ is a step up by $|I|$ units.

\emph{New coordinates.} Fix $I$ and $A$. Exchange the roles of $X$ and $Y$, and apply Lemma~\ref{lem:project} in each block of $I$ to $A$ and all $y$ that serve it. In each block insert the coordinates of $\tilde y$ after those of $y$. The winners are still those for the old coordinates. Two of these longer vectors $y,y'$ have at most ten sign changes. Indeed, if $y-y'$ has only one sign in a block, then so has $\tilde y-\tilde y'$. In each of the at most two other blocks there are at most two sign changes in the new coordinates, and two where they begin and end. So these vectors change their order only a bounded number of times, and Sections~\ref{sec:ranks} and~\ref{sec:tree} still apply, with other constants.

Now apply Lemma~\ref{lem:scales} to the longer vectors, for the $|I|$ times in $I$, with total mass $|I|$, and only with the $O(Q^{-0.44}|I|^2)$ thresholds of the new coordinates. Let the list of $s$ contain $Qs$. Consider a time $t\in I$ at which $y$ has the new scale $s$. If $s\le Q^{0.65}$, then $y$ stores a label for its bin of width $Qs$ among the vectors with scale $s$. By~\eqref{eq:range} the new coordinates have $H=O(Q^{-0.44}s\cdot Qs)$, so this takes $\lesssim Q^{0.28}s$ bits. If $s>Q^{0.65}$, and $t$ is an assigned winning time, then $y$ stores its label for the bin of width $W_*$ for the old coordinates, as for an exception. This takes $\lesssim Q^{1.005}$ bits.

\emph{Length for $y$.} For each $A$ we have $\sum_ts^\alpha=O(|I|)$ for the new scales. So we need $\lesssim|I|(Q^{0.28+0.65(1-\alpha)}+Q^{1.005-0.65\alpha})\le|I|Q^{0.38}$ bits, also for the new scales and the names of the bins. By~\eqref{eq:served} this is $\lesssim TQ^{-0.02}$ in total.

\emph{Length for $x$.} For each of its intervals, $x$ is in one bin $A$. By Lemma~\ref{lem:bins}, for each $s\le Q^{0.65}$ it needs labels for $O(n_x(I)+|I|s/(Qs))$ bins. This takes $\lesssim(n_x(I)+|I|/Q)\,Q^{0.28+0.65}$ bits, and the sum over $I$ is $\lesssim T(Q^{-1.10}+Q^{-1})Q^{0.93}$. Finally, $x$ stores which intervals it has with $2T$ bits, the assigned times in each of them with $|I|$ bits, and the names of its bins $A$ with $O(T/Q^{0.47}+\sum_I|I|)$ bits.
\end{proof}

\subsection{A second mass}\label{sec:second}

Let $p$ be a probability vector on $Y$, and give each $y$ the additional mass $\pi_y=Tp_y$. The scales, the ordinary bins, the sets $\Theta_y$ and the numbers $a_y(t)$ do not change. Let $V^\pi$ be the changes of ranks for the masses $\pi$. We also use the sum of the old masses and $\mu\pi$, and write $r'$ and $V'$ for its ranks and their changes. We call $P_y(t)=(t,\,r'(y)\text{ at the start of }t)$ a \emph{point} of $y$, and measure distances in the plane by
\[ \delta\bigl((t,r),(t',r')\bigr)=\max\{|t-t'|,\,|r-r'|/2h\}. \]
The point $P_y(t)$ is \emph{good} if $t$ is critical for $y$ and $\mu V^\pi_y(J)\le h|J|$ for all $J\ni t$. Then
\begin{equation}\label{eq:good}
 V'_y(J)\le2h|J|\quad\text{for all }J\ni t,\qquad\text{so}\quad\delta(P_y(t),P_y(t'))\le|t-t'|+1 .
\end{equation}

\paragraph{Dense balls.}
Let $\Theta_y^+$ consist of the maximal intervals of $\Theta_y$, extended on both sides by $200$ times their length. For each $z$ and each $t\in\Theta_z^+$ put a mark of weight $\pi_z$ on $z$ at $t$, that is, on the point $P_z(t)$. The total weight is $O(T^2/v)$. Consider balls for the distance $\delta$ around points, with a power of two as radius. The \emph{weight} of a ball of radius $g$ is the weight of the marks in it, where marks with distance at most $g/2$ from the center count fully, and then the factor decreases linearly to $0$ at distance $g$. So the weight is a continuous function of $p$. We call the ball \emph{dense} if its weight is at least $\gamma hg^2$. Then $g\le T$, since $1/v$ is smaller than $\gamma h$. For a point $P$ let $\Lambda(P)$ be the maximum of $g-\delta(P,P')$ over all dense balls, with center $P'$ and radius $g$, and $0$ if this is negative. So $|\Lambda(P)-\Lambda(P')|\le\delta(P,P')$, and
\begin{equation}\label{eq:thin}
 \text{if }g>\Lambda(P),\text{ then the marks with distance at most $g/2$ from $P$ have weight less than }\gamma hg^2 .
\end{equation}

\paragraph{Neighbors.}
Let $t$ be critical for $y$, and its ordinary bin at $t$ large. The \emph{neighbors} of $y$ at $t$ are the $z$ in this bin with $a_z(t)\ge a_y(t)$ for which $P_z(t)$ is good.

\paragraph{Related vectors.}
We say that $y\ne z$ are \emph{related} if there are good points $P_y(t)$ and $P_z(t')$ with the following property. Let $\ell=\min\{a_y(t),a_z(t')\}$, and let $g$ be the smallest power of two with $g\ge512\ell$. Then $\ell>0$, the two points have distance at most $100\ell$, and the balls of radius $g$ around them are not dense.

\begin{lemma}\label{lem:second}
There is a $p$ such that for all $y$
\begin{enumerate}[label=(\alph*)]
\item there are $O(T/Q^{1.02})$ critical times $t$ with $\mu V^\pi_y(J)\le\frac12h|J|$ for all $J\ni t$, for which the ordinary bin of $y$ is large and the neighbors of $y$ have $\pi$-mass less than $\omega$;
\item if $y$ has less than the mass $W_*$ for $r'$, then the intervals $I$ of the binary tree with $|I|\ge g_0$ and $16|I|\le\Lambda(P_y(t))<32|I|$ for some $t\in I$ with good $P_y(t)$ cover $O(T/Q^{0.42})$ times;
\item all $z$ related to $y$ have together $\pi$-mass $O(\gamma hT/v)$.
\end{enumerate}
\end{lemma}
\begin{proof}
By Lemma~\ref{lem:kkm}, applied to the sum of three functions divided by the three bounds, it is enough to bound the averages with weights $p$, for all $p$.

(a) There are $O(K/H_0)$ large bins over all times. Indeed, each has more than $H_0$ thresholds between its members, and each threshold is counted for boundedly many bins, as ranks change by at most $h<W$ in a block. Let $\varphi_y(t)\in[0,1]$ be continuous in $p$, equal to $1$ if $\mu V^\pi_y(J)\le\frac12h|J|$ for all $J\ni t$, and $0$ if $P_y(t)$ is not good. For $y$ in a large bin at $t$ let $N_y(t)$ be the sum of $\varphi_z(t)\pi_z$ over all $z$ in this bin with $a_z(t)\ge a_y(t)$, including $z=y$. We count $t$ with the factor $\varphi_y(t)\min\{1,\max\{0,2-N_y(t)/\omega\}\}$. This is $1$ for the times in (a), as $N_y(t)$ is at most the mass of the neighbors. For the average consider one large bin, and among the $y$ in it with a positive factor the one with the smallest $a_y(t)$. Then $N_y(t)<2\omega$, and all others contribute to this sum. So the factors times $\pi_y$ have sum at most $2\omega$ for this bin. The average is at most $O(K/H_0)\cdot2\omega/T=O(TQ^{-0.99-1.85+1.82})$.

(b) Let $|I|=b_0$ and $P=P_y(t)$ as in (b). There is a dense ball with a radius $g\ge\Lambda(P)\ge16b_0$ and a center at distance at most $g$ from $P$. Let $J$ consist of all times at distance at most $2g$ from $t$. It contains $I$ and the times of the ball, and $g\le|J|\le5g$. By~\eqref{eq:good} the rank $r'$ of $y$ differs from that of each mark in the ball by at most $2h(2g+|J|)\le20h|J|$, at the time of the mark. The same is true for marks on $y$ itself, since $W_*<hg_0$. So all times in $I$ are crowded for $y$ and the masses of $r'$, with $b=2h$ and the marks above, and with $\gamma/100$ in place of $\gamma$. By Lemma~\ref{lem:marks} the average number of such times is $O\bigl((T^2/v)/(\mu\gamma T)\bigr)=O(T/Q^{0.42})$.

(c) First let $a_y(t)\le a_z(t')$ in the definition. Consider one maximal interval of $\Theta_y$, of length $\ell$, and fix a good point $P=P_y(t_0)$ of $y$ in it for which the ball of radius $g$ is not dense. Let $z$ be related to $y$ by a time $t$ in this interval. Then $\ell$ consecutive times around $t'$ are in $\Theta_z$, and by~\eqref{eq:good} the points of $z$ at these times have distance at most $110\ell\le g/2$ from $P$. They have marks of weight $\pi_z$. Since the ball is not dense, all marks there have weight $O(\gamma h\ell^2)$. So these $z$ have $\pi$-mass $O(\gamma h\ell)$. The sum over all intervals of $\Theta_y$ is $O(\gamma hT/v)$, for all $y$ and all $p$.

Now let $a_y(t)>a_z(t')$. Here we bound the average. First we fix $z$ and count such $y$. Let $I$ be the maximal interval of $\Theta_z$ with $t'\in I$, and $\ell=|I|$. The same argument, with $y$ and $z$ exchanged, shows that the $y$ related to $z$ in this way have $\pi$-mass $O(\gamma h\ell)$, and together $O(\gamma hT/v)$ for all $I$. So
\[ \sum_yp_y\sum_z\pi_z=\sum_zp_z\sum_y\pi_y=O(\gamma hT/v), \]
where the sums are over all pairs $y,z$ with $a_y(t)>a_z(t')$.
\end{proof}

\subsection{The remaining pairs}\label{sec:last}

Take $p$ from Lemma~\ref{lem:second}. Let $y$ make an exception at $t$ in the following cases.
\begin{itemize}
\item We have $\mu V^\pi_y(J)>\frac12h|J|$ for some $J\ni t$. By~\eqref{eq:maximal} these are $O(T/Q^{1.22})$ times.
\item The ordinary bin is large, and the neighbors have mass less than $\omega$. By Lemma~\ref{lem:second}(a) there are $O(T/Q^{1.02})$ such times that are not in the first case.
\item Charge $\pi_z$ to each time at which some $z$ related to $y$ changes its order relative to $y$. There is an interval $J\ni t$ with more than $2\kappa h|J|$ charges. By Lemma~\ref{lem:second}(c) and the covering argument for~\eqref{eq:maximal} these are $O\bigl(\gamma hT/(v\kappa h)\bigr)=O(T/Q^{1.03})$ times.
\end{itemize}
For each $x$ we now consider the points $P=P_y(t)$ for all pairs of Case~3 that are left, with a large ordinary bin. If $P$ and $P'$ are two of them at times $t<t'$, then by Lemma~\ref{lem:winner} and~\eqref{eq:good}
\begin{equation}\label{eq:down}
 r'(P)-r'(P')\le4h(t'-t+1).
\end{equation}

\emph{Heavy bins.} Let $x$ store labels for all large bins for which all vectors with old ranks in this bin have together at least the mass $W_*$ for $r'$. At each time, $r'$ goes up by $W_*$ for each of these bins but the first and the last. So by~\eqref{eq:down} there are $O(T/Q^{1.24}+Th/W_*)=O(T/Q^{1.01})$ of them, as in Lemma~\ref{lem:bins}. From now on we consider the other bins. So points at the same time in the same bin have distance at most $W_*/2h<g_0$.

\emph{Assigned pairs.} If $\Lambda(P)>64a_x(t)$, we assign the pair to the interval $I\ni t$ of the binary tree with $16|I|\le\Lambda(P)<32|I|$. Then $|I|>2a_x(t)\ge2g_0$. We check the conditions of Lemma~\ref{lem:assigned}.

For $y$, all its points at times in $I$ have distance at most $|I|$ from $P$, so there $15|I|\le\Lambda<33|I|$. If two intervals of $y$ intersect, one contains the other, and it follows that their lengths differ at most by a factor of two. So the intervals with $\log|I|$ even are disjoint, and so are the others. By Lemma~\ref{lem:second}(b) their total length is $O(T/Q^{0.42})$.

For $x$, consider $u(P)=16t+r'(P)/2h$. By~\eqref{eq:down}, if $P$ is before $P'$ in time, or at the same time with a smaller rank, then $\delta(P,P')\le u(P')-u(P)$. So we can think of all points of $x$ as points on a line of length $O(T)$, and $\Lambda$ changes at most as fast as $u$. For each interval $I$ of $x$ take a point $P_I$ that led to it, and the interval of length $2|I|$ around $u(P_I)$ on this line. If two of them intersect, for $I$ and $I'$ with $|I'|\le|I|$, then $32|I'|>\Lambda(P_{I'})\ge16|I|-2|I|$, so $|I'|\ge|I|/2$. Also the times of $P_I$ and $P_{I'}$ differ by less than $|I|$. So each point on the line is in boundedly many of these intervals, and $\sum_I|I|=O(T)$. Moreover, if two points at the same time lead to $I$ and $I'$ with $|I|\ge4|I'|$, then $\Lambda$ differs by at least $16|I|-32|I'|\ge8|I|$, so they have distance more than $g_0$ on the line. So $\sum_In_x(I)=O(T/Q^{1.24}+T/g_0)$, where we consider the $I$ with even and with odd $\log|I|$ separately.

\emph{Pairs that are not assigned.} Now $\Lambda(P)\le64a_x(t)$ and $a_x(t)<a_y(t)$. Consider one of the maximal intervals of~\eqref{eq:xlong} for $x$, of length $a\ge g_0$, and all points of $x$ in it for which $r'$ is in a given interval of length $2ha$. We call this a \emph{window}. Keep one point for each bin and time. Let $Z$ be the set of all neighbors for these points. We need three facts.
\begin{itemize}
\item \emph{$Z$ is small.} Any two points in the window have distance at most $a$. Fix one of them, $P_0$. For $z\in Z$ there is a time $t'$ with $a_z(t')>a$ such that $P_z(t')$ is good and has distance at most $g_0\le a$ from some point in the window. So at $a$ consecutive times $z$ has marks with distance at most $5a$ from $P_0$. By~\eqref{eq:thin} with a radius between $64a$ and $128a$, the $\pi$-mass of $Z$ is $O(\gamma ha)$.
\item \emph{All $z\in Z$ are related} to all $y\ne z$ with a point in the window. Indeed, $a_y(t)>a$ and $a_z(t')>a$, the distance of their points is at most $2a$, and $\Lambda$ is at most $65a$ at both, so balls with larger radius around them are not dense.
\item Each of the bins contains $\pi$-mass at least $\omega$ of $Z$.
\end{itemize}
Now use the ranks for the masses $\pi$ on $Z$ and $0$ elsewhere. They are $O(\gamma ha)$. From each time to the next they go down by at most $4\kappa h|J|$, where $J$ is the interval between them, because of the last kind of exceptions. This is $O(\kappa ha)$ in total. At a time with $k$ bins they go up by at least $(k-2)\omega$. So the number of bins in the window is at most $O(\kappa ha/\omega)$, and two for each time at which $x$ has points in the window.

It remains to add up. Let $r_{\max}$ and $r_{\min}$ be the largest and smallest value of $r'$ for the points of $x$ in one of the maximal intervals. There are at most $(r_{\max}-r_{\min})/2ha+2$ windows for it. By~\eqref{eq:down}, $r_{\max}$ for one interval is at most $r_{\min}$ for the next one plus $4h$ times the length that they span. So the sum of $r_{\max}-r_{\min}$ over all intervals is $O(hT)$, and the sum of $ha$ over all windows is $O(hT)$ as well. The number of pairs of a window and a time is $O(T/Q^{1.24}+T/g_0)$ as in Lemma~\ref{lem:bins}, since windows have height at least $2hg_0$. Altogether $x$ needs labels for only
\[ O\Bigl(\frac{\kappa hT}{\omega}+\frac T{g_0}+\frac T{Q^{1.24}}\Bigr)=O\Bigl(\frac T{Q^{1.05}}\Bigr) \]
large bins. Each has $\lesssim Q^{0.98}$ bits. So all pairs are settled with $O(T)$ bits. At each leaf of the tree that the decoder reaches, it tries everything that the two labels have in common. Each time it gets the exact minimum for this block, and at the winning time there is something in common. The numbers $d,K,T$ need $O(\log d)=O(T)$ bits. This proves Theorem~\ref{thm:vec}.\hfill$\square$

\paragraph{Acknowledgment.}
The authors used Claude for ideas and for revising the text, and take full responsibility for the content.

\end{document}